\RequirePackage{fix-cm}
\documentclass[twocolumn,tighten]{aastex631}
\usepackage{amsmath}
\usepackage{booktabs}
\usepackage{etoolbox}
\makeatletter

\def\subsection{\@startsection{subsection}{2}{\z@}{5.0pt plus 1pt minus 1pt}{2.0pt}
  {\normalsize\itshape\centering}}
\newcommand{\keepheading}[1]{\par\penalty-100\begingroup\setlength{\dimen@}{#1}\dimen@ii\pagegoal\advance\dimen@ii-\pagetotal
  \ifdim\dimen@>\dimen@ii\ifdim\dimen@ii>\z@\vfil\fi\break\fi\endgroup}
\makeatother

\newcommand{\jA}{WD~J0426$-$5025}
\newcommand{\jB}{J0056$-$3347}
\newcommand{\jC}{PM~J05372+6759}
\newcommand{\jD}{WD~J0758+3544}
\newcommand{\dinv}{\,d$^{-1}$}
\newcommand{\Msun}{\,M_\odot}

\shorttitle{Massive White Dwarf Spin Evolution from Gaia DR4}
\shortauthors{Xiang \& Li}

\begin{document}

\title{Surviving the Supernova Threshold: New Constraints on Massive White Dwarf Spin Evolution from Gaia DR4}

\correspondingauthor{Tao Xiang}
\author{Tao Xiang}
\affiliation{JouleBeat Research}
\email{tao@joulebeat.com}

\author[0009-0007-1823-3178]{Qiming Li}
\affiliation{JouleBeat Research}

\begin{abstract}
Massive, magnetic, fast-spinning white dwarfs are likely remnants of mergers that approached the Chandrasekhar mass without exploding; their spins record how much angular momentum survives. Searching Gaia DR4 below the period range of its variability classification, we found three new periods and corrected a fourth, each confirmed by independent data spanning over 12 years. The most striking is \jA, a $1.26$--$1.31\Msun$, 50--100\,MG white dwarf whose 4.64\,min variability implies a 4.64 or 9.28\,min spin, for one or two magnetic poles. Its 12-year timing strongly disfavors a close binary origin. On standard cooling tracks it is about 1.1\,Gyr old, versus only 0.4\,Gyr for \jB, a 17.12\,min rotator of nearly equal mass. If these model-dependent ages hold, the older star spins faster, a direct observational constraint on the angular-momentum evolution of merger remnants. We also find a 48.63\,min spin in \jD\ and double the published spin period of \jC\ to 55.90\,min. Near-Chandrasekhar magnetic white dwarfs with known sub-20\,min spins now number five, or six with candidate \jB. We conducted this search with JouleBeat-0, a self-refining, physics-gated discovery engine that autonomously diagnosed a missed benchmark binary and redesigned its own frequency search from data alone, turning an unsuccessful initial pass into four verified discoveries.\vspace{-11pt}
\end{abstract}

\keywords{White dwarf stars (1799) --- Magnetic stars (995) --- Stellar rotation (1629) --- Type Ia supernovae (1728) --- Time domain astronomy (2109)\vspace{-9.5pt}}

\section{Introduction}\label{sec:intro}

A carbon--oxygen white dwarf merger near the Chandrasekhar mass, $M_{\rm Ch}$, ends either in carbon ignition and a Type Ia supernova or as a single ultramassive white dwarf. Isolated white dwarfs typically rotate over hours to days \citep{Hermes2017}, whereas merger products may be strongly magnetized \citep{Ferrario2015} and spin far faster. Remnant models predict 10--20\,min spins, set by the angular momentum the inflated product keeps while contracting onto the cooling track, with the most massive (${\gtrsim}1.2\Msun$) remnants reaching 5--10\,min \citep{Schwab2021}. These models conserve angular momentum thereafter and omit magnetic braking during cooling. A minutes-long spin in an ultramassive magnetic white dwarf thus points to a merger that approached $M_{\rm Ch}$ without exploding, and its cooling age tells how long that spin has survived.

Many ultramassive white dwarfs within 100\,pc are likely merger products \citep{Kilic2021a,Kilic2023,Jewett2024}, yet only four isolated magnetic white dwarfs with $M\ge1.25\Msun$ and $P<20$\,min are known---SDSS~J2211+1136 \citep{Kilic2021b}, ZTF~J1901+1458 \citep{Caiazzo2021}, inferred-magnetic J0718+3731 \citep{Jewett2024}, and RE~J0317$-$853 \citep{Barstow1995,Ferrario1997}---two with $P<10$\,min (excluding non-magnetic WD~J1832+0856 at $1.318\Msun$, 5.88\,min; \citealt{Pshirkov2020}). Are rapid magnetic survivors intrinsically rare, quickly braked by their fields, or missed by surveys of limited cadence?

\begin{figure*}[t]
\centering
\includegraphics[width=0.603\textwidth,trim=8 5 2 8,clip]{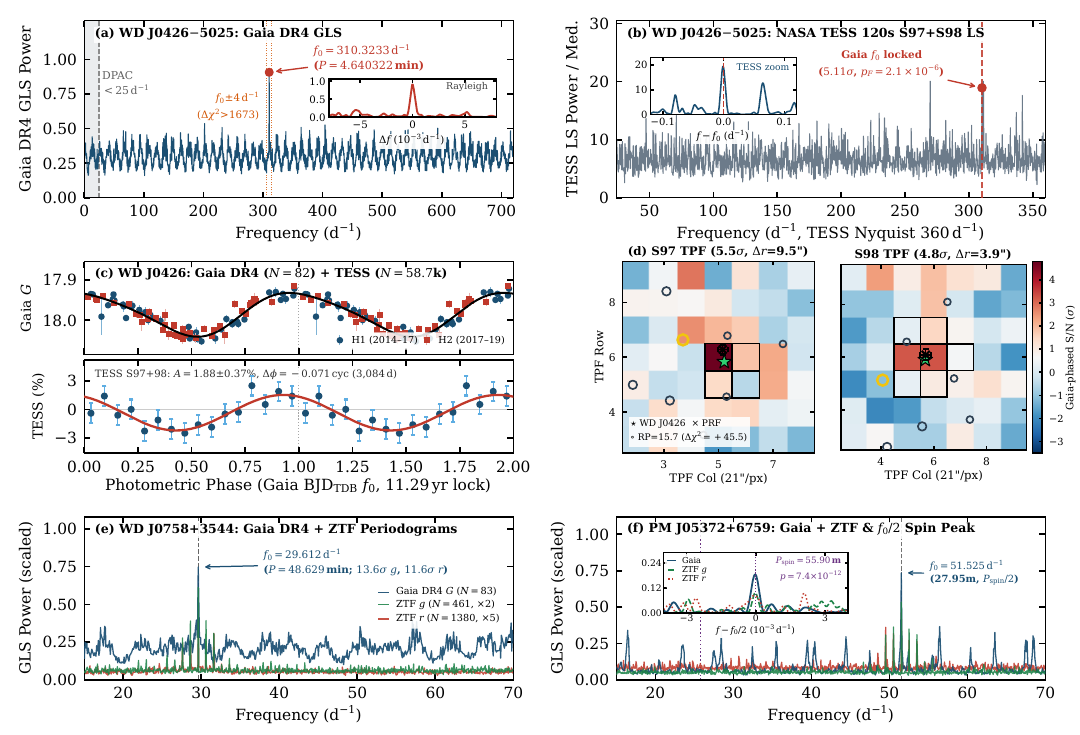}
\vspace{-3.5pt}
\caption{(a) Gaia DR4 GLS of \jA\ (DPAC range $<25$\dinv\ shaded); $f_0=310.3233$\dinv\ (4.640322\,min) beats 6\,h sidelobes by $\Delta\chi^2_{\rm raw}>1673$. (b) TESS S97+S98 at $f_0$ ($5.11\sigma$). (c) Gaia halves and binned TESS ($\Delta\phi=-0.071\pm0.045$\,cyc after 3,084\,d). (d) TESS pixel S/N ($\Delta\chi^2=53.1$). (e) \jD\ in Gaia+ZTF at 29.612\dinv\ (48.629\,min). (f) \jC\ at 51.525\dinv\ ($P_{\rm spin}/2=27.95$\,min); inset: $f_0/2$ (55.90\,min, 3-band Fisher $p=7.4\times10^{-12}$).}
\label{fig:wd0426}
\end{figure*}

Gaia DR4 opens this regime. It publishes all-sky $G$-band epoch photometry over $\approx5.2$--5.4\,yr \citep{Gaia2016,Gaia2026}, and its 40--44.2\,s transits retain $>95\%$ of a sinusoidal amplitude at 4.64\,min. Yet the general variability classification of the Gaia Data Processing and Analysis Consortium (DPAC) searches only below 25\dinv\ ($P>57.6$\,min; \citealt{Chornay2026}). Below 57.6\,min, we report new periods of 4.64, 17.12, and 48.63\,min alongside a doubled spin period for \jC\ (Figure~\ref{fig:wd0426}), each verified independently over $\ge12$\,yr. Two of them, nearly equal in mass but not in cooling age, test how remnant spins evolve during cooling.

\keepheading{5\baselineskip}
\section{Search and Verification}\label{sec:method}\label{sec:sample}

\begin{figure*}[t]
\centering
\includegraphics[width=0.587\textwidth,trim=11 12 6 10,clip]{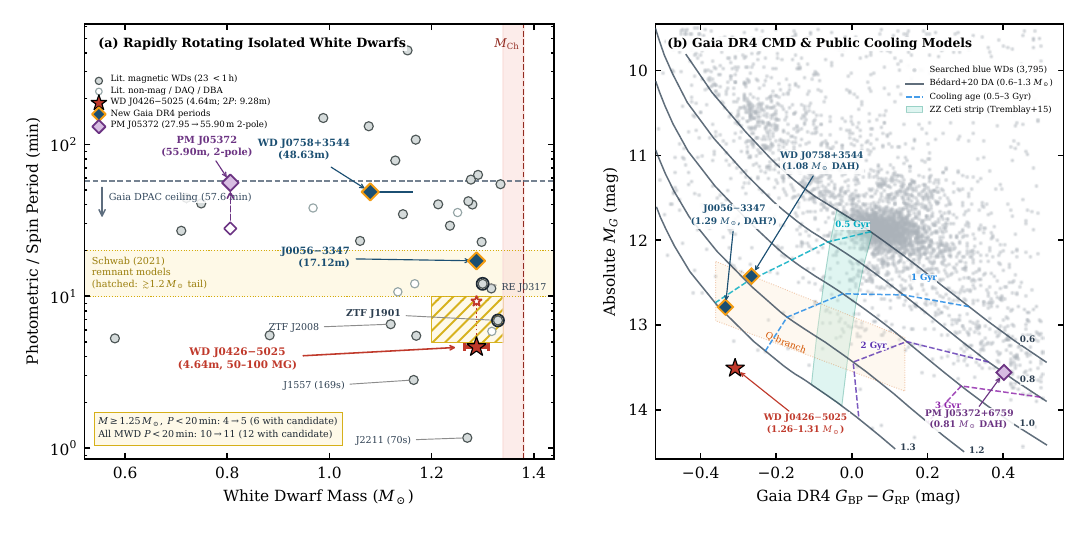}
\vspace{-3.5pt}
\caption{(a) Mass--period plane: 23 prior magnetic white dwarfs ($P<1$\,h), our three new periods, and \jC\ ($27.95\rightarrow55.90$\,min); \citet{Schwab2021} model band shaded (hatched: 5--10\,min tail for ${\gtrsim}1.2\Msun$). Badges count magnetic white dwarfs only (including inferred-magnetic J0718+3731): $M\ge1.25\Msun$, $P<20$\,min ($4\to5$; six with candidate \jB) and all $P<20$\,min ($10\to11$; 12). (b) Sample CMD with pure-H tracks (0.6--1.3$\Msun$), 0.5--3\,Gyr isochrones \citep{Bedard2020}, ZZ~Ceti strip \citep{Tremblay2015}, and Q branch \citep{Cheng2019}.}
\label{fig:pop}
\end{figure*}

We searched 3,795 blue Gaia DR4 white dwarfs with $G_{\rm BP}-G_{\rm RP}<0.50$, $M_G>9.5$, RUWE\,$<1.35$, zero IPD multi-peak fraction, and $|C^{*}|<0.15$ (Figure~\ref{fig:pop}b). All four targets have $P_{\rm WD}\ge0.993$ \citep{Gentile2021}, RUWE\,$\le1.016$, and no Gaia neighbors within $5''$ brighter than $G + 4$\,mag. All four are flagged \texttt{VARIABLE} in the DPAC classification tables, yet none appears in the 13 Specific Object Studies tables, including \texttt{vari\_short\_timescale} (20\,min--1\,d).

\begin{table*}[t]
\centering
\caption{Physical Parameters, Multi-Survey Period Detections, and 12\,yr Free-Phase Timing\label{tab:master}}
\vspace{1.5pt}
\footnotesize
\renewcommand{\arraystretch}{0.90}
\setlength{\tabcolsep}{3pt}
\begin{tabular*}{\textwidth}{@{\extracolsep{\fill}}lcccc@{}}
\toprule
\multicolumn{5}{@{}l}{\textit{Panel A: Physical and Atmospheric Properties}} \\
\midrule
Target & $d$ (pc) / $G$ (mag) & $T_{\rm eff}$ (kK) & $M$ ($M_\odot$) & Type, $B$ (Ref.) \\
\midrule
\jA & 78.8 / 17.99 & $17.9\pm1.6$ & $1.264/1.312^{a}$ & DAH, 50--100\,MG (1,2) \\
\jB & 96.9 / 17.72 & $26.2\pm0.7$ & $1.288^{+0.007}_{-0.006}$ & DAH?, --- (3) \\
\jC & 35.1 / 16.28 & $7.76\pm0.03$ & $0.806\pm0.006$ & DAH, 1.13\,MG (4,5) \\
\jD & 155.4 / 18.38 & 17.4 & 1.08 & DAH, --- (5,6) \\
\midrule
\end{tabular*}

\vspace{-3pt}
\begin{tabular*}{\textwidth}{@{\extracolsep{\fill}}lccccc@{}}
\multicolumn{6}{@{}l}{\textit{Panel B: Multi-Survey Period Detections and 12\,yr Free-Phase Timing}} \\
\midrule
Target & Gaia GLS (FAP) & TESS / ZTF & ATLAS \#1 ($c{+}o$; $A_c/A_o$) & 12\,yr $P_{\rm spin}$ (min) & $|P/\dot P_{\rm spin}|$ (Myr; span) \\
\midrule
\jA & 0.911 ($1.1{\times}10^{-34}$) & $5.11\sigma$ / --- & $17.90\sigma$; 1.67(22) & 4.64032152(13)$^{b}$ & $>20.45^{c}$ (12.21\,yr) \\
\jB & 0.674 ($1.3{\times}10^{-10}$) & $8.73\sigma$ / --- & $14.37\sigma$; 1.07(16) & 17.1227649(20) & $>5.42$ (12.32\,yr) \\
\jC & 0.735 ($3.4{\times}10^{-45}$) & --- / $f_0/2^{d}$ & $10.22\sigma$; 1.68(33) & 55.8956724(83)$^{d}$ & --- (12.25\,yr) \\
\jD & 0.747 ($2.6{\times}10^{-17}$) & --- / $13.6\sigma$, $11.6\sigma$ & $8.73\sigma$; 1.58(39) & 48.629119(14) & --- (12.23\,yr) \\
\bottomrule
\end{tabular*}
\vspace{-2pt}
{\scriptsize\raggedright\textbf{Note.} Fixed-frequency S/N. ATLAS spans 4.94, 11.15, 11.15, 11.13\,yr (\jA: difference images; others: reduced). Gaia: $N=82$, 73, 183, 83; LOO$_{\rm min}=0.900$, 0.646, 0.727, 0.728; $H_1/H_2=0.928/0.906$ (\jA), $0.528/0.828$ (\jB); $f_0/2$ $p_F=0.39$, 0.26, $1.3\times10^{-8}$, $6.0\times10^{-3}$ (\jD: unconfirmed). Timing: Gaia+ATLAS plus TESS (\jA) or ZTF (\jC, \jD); $\dot f$: $+2.78\sigma^{c}$, $-1.17\sigma$, $-1.49\sigma$, $-0.82\sigma$. Refs: (1)~\citealt{Kilic2021a}; (2)~\citealt{Kilic2023}; (3)~\citealt{Jewett2026}; (4)~\citealt{Vincent2024}; (5)~\citealt{Hardy2023}; (6)~\citealt{Gentile2021}; prior \jC: \citealt{OliveiraDaRosa2024}. $^{a}1.264\pm0.019$ (ONe)/$1.312\pm0.016$ (CO). $^{b}$Single pole; two-pole: $9.2806$\,min. $^{c}$Not significant (\S\ref{sec:j0426}); $3\sigma$ bounds use $|\dot f|+3\sigma_{\dot f}$. $^{d}P_{\rm phot}=P_{\rm spin}/2=27.9478360(42)$\,min; $f_0/2$ $p_F=5.8\times10^{-4}$ (ZTF $g$), $1.8\times10^{-3}$ ($r$), 0.032 (ATLAS).\par}
\end{table*}

\subsection{Time Standards and Periodograms}\label{sec:time}

Gaia BJD$_{\rm TCB}$ and ZTF HJD$_{\rm UTC}$ \citep{Bellm2019} times were converted to BJD$_{\rm TDB}$. ATLAS \citep{Tonry2018,Smith2020} time-stamps exposure starts in its forced photometry \citep{Shingles2021}; shifting $\mathrm{MJD_{OBS}}$ by $+15$\,s to 30\,s exposure midpoints aligns the \jA\ ATLAS and TESS phases ($-0.0085\pm0.0092$\,cyc). Periodograms use floating-mean generalized Lomb--Scargle (GLS) \citep{Zechmeister2009} and analytic false-alarm probabilities (FAP; \citealt{Baluev2008}). Nested $F$-tests probe $2f_0$ and $f_0/2$ power at each 12\,yr timing frequency, adding one sinusoid to a weighted fit of per-band offsets plus an $f_0$ sinusoid, with $p_F$ from $F(2,N-k_2)$ for $k_2$ fitted parameters.

\subsection{Closed-loop Self-diagnosis and Verification}\label{sec:loop}

We ran the search in JouleBeat-0, a self-refining, physics-gated discovery engine, under our scientific direction. Each pass embeds four ultracompact binary controls: SDSS J0651+2844 (ellipsoidal, $P_{\rm orb}/2=6.3767$\,min; \citealt{Hermes2012}), ZTF J1539+5027 (6.910\,min; \citealt{Burdge2019}), AM~CVn (17.146\,min), and V407~Vul (9.484\,min).

The initial pass ($10^5$ frequencies over 24--360\dinv) returned no candidate passing its gates: it missed SDSS~J0651+2844 and all four stars reported here. Its peak fell at a wrong period for the benchmark and for \jB, \jC, and \jD\ (errors of 5\%--75\%), and within 0.01\% for \jA, which nonetheless failed the coherence and alias gates. From these failures JouleBeat-0 diagnosed the cause: over $T\approx1{,}950$\,d the Rayleigh width $1/T$ is 6.6 times narrower than the grid step, so peaks fall between grid points. It then redesigned the search, refining the grid 20-fold to $4.19\times10^6$ frequencies over 24--720\dinv\ ($P=2$--60\,min; $\approx3\times$ Rayleigh oversampling).

\begin{figure*}[t]
\centering
\includegraphics[width=0.587\textwidth,trim=13 1 0 1,clip]{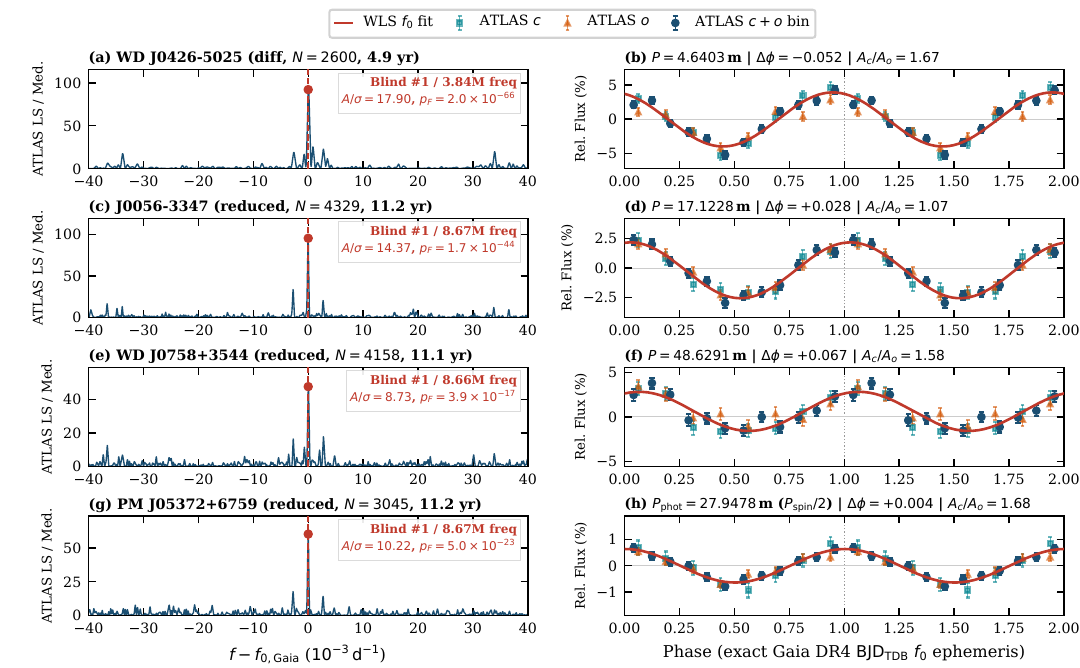}
\vspace{-4.5pt}
\caption{ATLAS photometry on the Gaia DR4 BJD$_{\rm TDB}$ ephemerides (\jA: 4.94\,yr; others: 2015--2026). (a, c, e, g) $c+o$ GLS periodograms; each peak ranks first among $3.84$--$8.67\times10^6$ blind frequencies over 10--720\dinv. (b, d, f, h) Folded $c$, $o$, and binned $c+o$ flux ($|\Delta\phi|\le0.067$\,cyc); panel (h) folds \jC\ on $P_{\rm phot}=P_{\rm spin}/2=27.9478$\,min.}
\label{fig:atlas}
\end{figure*}

The refined pass recovered SDSS~J0651+2844 to 0.0002\% in period, all four signals reported here at their true periods, and 49 previously catalogued variables blindly. The other three controls (eclipsing and inspiraling, or flickering) lie outside the single-harmonic, constant-period regime. Candidates then pass six deterministic gates: (1) split-half phase coherence; (2) leave-one-out (LOO) stability; (3) rejection of Gaia scanning-law combs; (4) exclusion of low-frequency aliases; (5) multi-band $f_0/2$ and $2f_0$ tests for two-pole period doubling; and (6) free-phase $|\dot P|$ bounds from $>12$\,yr of timing against gravitational-wave inspiral. We then fit TESS 120\,s light curves \citep{Ricker2015} and ZTF $g$, $r$ photometry at the fixed Gaia frequency and localized TESS signals in target-pixel files \citep{Higgins2023}. Blind ATLAS $c$, $o$ searches rank all four signals first, in phase with Gaia to $|\Delta\phi|\le0.067$\,cyc (Figure~\ref{fig:atlas}).

\keepheading{6\baselineskip}
\section{Results}\label{sec:results}

\subsection{\texorpdfstring{\jA}{WD J0426-5025}: At the Fast Edge}\label{sec:j0426}

\jA\ lies at 78.8\,pc, with $M=1.264$ or $1.312\Msun$ (ONe or CO; \citealt{Kilic2021a}). Magellan/MagE spectra show a 50--100\,MG magnetic hydrogen-atmosphere (DAH) white dwarf \citep{Kilic2023}. At 17.9\,kK it lies well blueward of the ZZ~Ceti instability strip \citep{Tremblay2015}, disfavoring $g$-mode pulsations.

Gaia DR4 detects the 4.64\,min signal at a 4.81\% flux semi-amplitude, with a first harmonic ($F(2,77)=9.82$, $p_F=1.6\times10^{-4}$) but no subharmonic (Figure~\ref{fig:wd0426}a); it passes every resampling gate. TESS recovers it despite heavy blending; pixel-level fits place the source within half a $21''$ pixel of the target ($6.98\sigma$ for 2\,dof; Figure~\ref{fig:wd0426}d); moving it to the $34.5''$ or $19.9''$ neighbor worsens the fit by $\Delta\chi^2=+45.5$ or $+17.5$.

An ultracompact double white dwarf with $P_{\rm orb}=2P=9.28$\,min could instead produce ellipsoidal modulation. Over the 12.21\,yr spanned by Gaia, ATLAS, and TESS, the fitted frequency drift ($+2.78\sigma$) is not significant ($\chi^2_{\rm const}=8.78$, 2\,dof, $p=0.012$); the conservative $3\sigma$ bound yields $|\dot P_{\rm spin}|<4.31\times10^{-13}$\,s\,s$^{-1}$ (Figure~\ref{fig:gallery}d). For the tested circular, detached, gravitational-wave-driven orbit, any companion has $M_2<0.0074\Msun$ (CO) or $<0.0076\Msun$ (ONe). The signal is therefore rotational, from one magnetic pole (4.640\,min) or two symmetric poles (9.281\,min). The two-pole spin lies in the 5--10\,min tail characteristically predicted for ${\gtrsim}1.2\Msun$ remnants \citep{Schwab2021}, and the single-pole spin lies below it.

\subsection{\texorpdfstring{\jB}{J0056-3347}: a Spin inside the Model Band}\label{sec:j0056}

\jB\ (HBQS~0054$-$3403) falls inside the main model range. This $1.288^{+0.007}_{-0.006}\Msun$ CO-core white dwarf at 96.9\,pc (26.2\,kK, tentative DAH; \citealt{Jewett2026}) rotates at 17.12\,min with no subharmonic (Figure~\ref{fig:gallery}a), confirmed by four TESS sectors and ATLAS (Figure~\ref{fig:atlas}c,d). Its ephemeris (Table~\ref{tab:master}) gives $|\dot P|<6.00\times10^{-12}$\,s\,s$^{-1}$, and tidal distortion at $2P=34.25$\,min would be $\lesssim10^{-6}$\,mag, ${>}10^4\times$ below the observed amplitude.

\subsection{\texorpdfstring{\jC}{PM J05372+6759}: a Two-pole Period Doubling}\label{sec:j0537}

\begin{figure*}[t]
\centering
\includegraphics[width=0.587\textwidth,trim=13 9 0 12,clip]{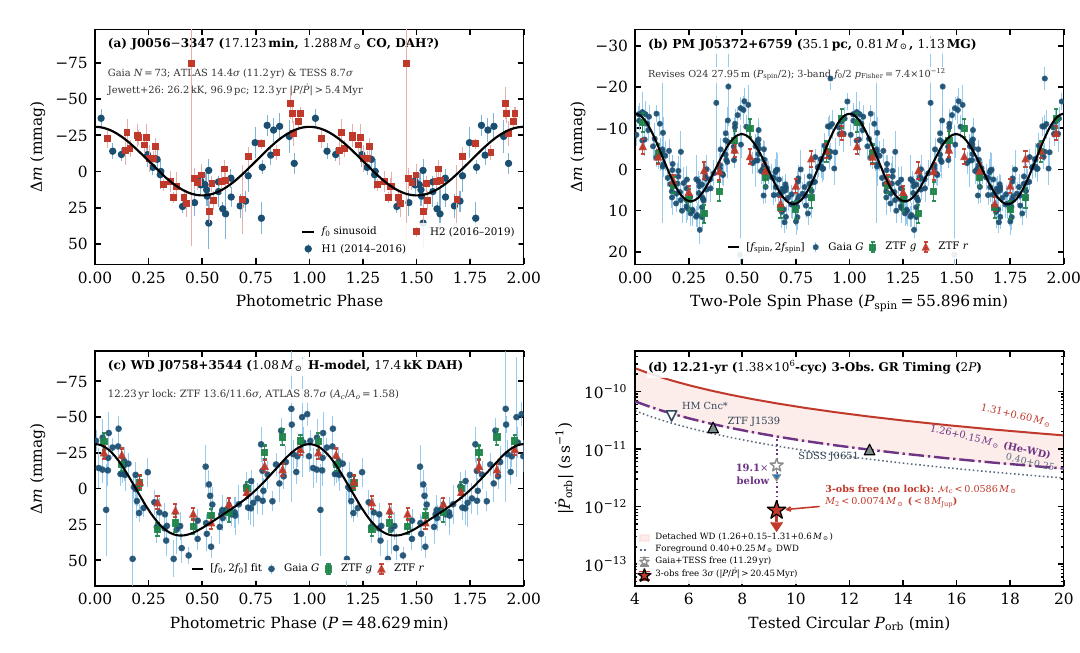}
\vspace{-4pt}
\caption{(a) Gaia $G$ fold of \jB\ (17.123\,min). (b) Gaia and ZTF $g$, $r$ fold of \jC\ at $P_{\rm spin}=55.896$\,min, twice the published 27.95\,min. (c) 12.23\,yr Gaia+ZTF fold of \jD\ (48.629\,min). (d) $3\sigma$ bound for \jA\ (12.21\,yr; $P_{\rm orb}=2P$) versus detached double white dwarfs, ZTF~J1539+5027, SDSS~J0651+2844, and HM~Cnc \citep{Strohmayer2005}.}
\label{fig:gallery}
\end{figure*}

\jC, a cool $0.806\Msun$ DAH at 35.1\,pc \citep{Vincent2024} with $B=1.134$\,MG \citep{Hardy2023}, was listed at 27.95\,min \citep{OliveiraDaRosa2024}, the dominant Gaia peak (FAP $=3.4\times10^{-45}$). Gate~5 finds coherent $f_0/2$ power in four independent datasets: Gaia $G$ ($F(2,178)=20.2$, $p_F=1.3\times10^{-8}$) and ZTF $g$, $r$ combine to Fisher $p=7.4\times10^{-12}$ (Figure~\ref{fig:wd0426}f), and adding ATLAS $c+o$ gives $p=3.5\times10^{-12}$, assuming independent noise across surveys. The spin period is therefore 55.896\,min, with two unequal poles producing the dominant signal at $P_{\rm spin}/2$ (Figure~\ref{fig:gallery}b).

\subsection{\texorpdfstring{\jD}{WD J0758+3544}: a 48.6 min Rotator}\label{sec:j0758}

\jD\ is a 17.4\,kK spectroscopic DAH \citep{Hardy2023} with $M=1.08\Msun$ from H-atmosphere fits \citep{Gentile2021} ($1.16\Msun$ from an XP DB fit; \citealt{Vincent2024}). Gaia shows marginal $2f_0$ and $f_0/2$ power (both $p_F=6.0\times10^{-3}$); 7.6\,yr of ZTF $g$, $r$ photometry detects $f_0$ independently (Figure~\ref{fig:wd0426}e), and ATLAS confirms it blindly (Figure~\ref{fig:atlas}e,f). Because neither is confirmed in ZTF or ATLAS, we adopt 48.629\,min as the spin period (Figure~\ref{fig:gallery}c).

\keepheading{5\baselineskip}
\section{Discussion}\label{sec:census}

At nearly equal mass, \jA\ (17.9\,kK) is cooler than \jB\ (26.2\,kK; Figure~\ref{fig:pop}b): on CO tracks their photometric cooling ages are ${\approx}1.1$ and 0.4\,Gyr \citep{Bedard2020}, and the ONe solution for \jA\ is older still (1.3\,Gyr; \citealt{Kilic2021a}). Yet \jA\ spins 3.7 times faster (1.8 times for two poles). Similar initial spins followed by magnetic braking would leave the older, 50--100\,MG star slower; the inverted order instead points to a spread in retained angular momentum (e.g., set by giant-phase MHD winds; \citealt{Cheng2025}), braking efficiency, or field topology.

Later spin-up of \jA\ is excluded or disfavored: 12.21\,yr of timing excludes companions above $0.0076\Msun$ (\S\ref{sec:j0426}); VISTA VHS DR5 photometry \citep{McMahon2013} follows the photosphere ($J-H=-0.034\pm0.119$\,mag, vs.\ $-0.029$ for a $1.3\Msun$ pure-H model at 17.9\,kK; \citealt{Bedard2020}); and Magellan/MagE spectra show no emission lines \citep{Kilic2023}. Chromaticity separates spots from distortion: the three spectroscopic DAHs vary more strongly in the bluer ATLAS $c$ band ($A_c/A_o=1.58$--1.68; mean $1.66\pm0.17$), as expected if field-dependent opacity varies across the rotating surface, whereas geometric distortion is nearly achromatic; the flatter ratio of \jB, $1.07\pm0.16$ ($2.6\sigma$ below their mean), suggests a weaker field or a different surface inhomogeneity.

These photometric cooling ages assume standard single-star tracks, a shared core composition, and no late reheating or renewed spin-up; a CO/ONe mismatch or a crystallization-related delay such as that inferred on the Q branch \citep{Cheng2019} would shift them. Timing bounds only present-day spin-down ($|P/\dot P|>20.45$\,Myr), not the Gyr history of unknown initial spin and field topology. Masses are model-dependent, but both central masses of \jA\ exceed $1.25\Msun$ (the ONe value by ${<}1\sigma$), XP DB fits move no star across census bins, and the null $f_0/2$ of \jA\ excludes only strongly unequal poles.

From the literature \citep{Ferrario2015,Reding2020,Jewett2024,Hernandez2024,OliveiraDaRosa2024,Cristea2025,Williams2025} we compiled 23 isolated magnetic white dwarfs with $P<1$\,h (Figure~\ref{fig:pop}a), counting \jC\ once. The near-Chandrasekhar magnetic group ($M\ge1.25\Msun$, $P<20$\,min) grows from four to five confirmed members (six with candidate \jB), and from two to three below 10\,min even if \jA\ has two poles; both new rotators are bright ($G<18$) and within 100\,pc yet lacked published periods. Within these limits, a 4.64 or 9.28\,min spin kept through ${\approx}1$\,Gyr of cooling despite a 50--100\,MG field remains a constraint that models of merger-remnant angular-momentum evolution must reproduce. More broadly, these four discoveries show how a self-refining, physics-gated discovery engine, by diagnosing its own benchmark miss and redesigning its frequency search from the data alone, can open short-timescale regimes that static survey pipelines overlook.

\let\internallinenumbers\relax
\begin{acknowledgments}
JouleBeat-0, which includes language-model components, ran the search and assisted with drafting, editing, and code under the authors' scientific direction; the authors take full responsibility for all results. Public-data reproduction code is available from the corresponding author.
We thank the AWS Startup Team and Kery Peng for cloud computing infrastructure and support used in this work.
\end{acknowledgments}

\facilities{Gaia, TESS, PO:1.2m, ATLAS, VISTA}

\software{JouleBeat-0}

\bibliographystyle{aasjournal}
\bibliography{main}

\begin{thebibliography}{}

\bibitem[Baluev(2008)]{Baluev2008} Baluev, R.~V.\ 2008, \mnras, 385, 1279
\bibitem[Barstow et al.(1995)]{Barstow1995} Barstow, M.~A., Jordan, S., O'Donoghue, D., et al.\ 1995, \mnras, 277, 971
\bibitem[B\'edard et al.(2020)]{Bedard2020} B\'edard, A., Bergeron, P., Brassard, P., \& Fontaine, G.\ 2020, \apj, 901, 93
\bibitem[Bellm et al.(2019)]{Bellm2019} Bellm, E.~C., Kulkarni, S.~R., Graham, M.~J., et al.\ 2019, \pasp, 131, 018002
\bibitem[Burdge et al.(2019)]{Burdge2019} Burdge, K.~B., Coughlin, M.~W., Fuller, J., et al.\ 2019, \nat, 571, 528
\bibitem[Caiazzo et al.(2021)]{Caiazzo2021} Caiazzo, I., Burdge, K.~B., Fuller, J., et al.\ 2021, \nat, 595, 39
\bibitem[Cheng et al.(2019)]{Cheng2019} Cheng, S., Cummings, J.~D., \& M\'enard, B.\ 2019, \apj, 886, 100
\bibitem[Cheng \& Takata(2025)]{Cheng2025} Cheng, Y., \& Takata, J.\ 2025, \mnras, 539, 3013
\bibitem[Chornay et al.(2026)]{Chornay2026} Chornay, N., Holl, B., Rimoldini, L., et al.\ 2026, arXiv:2612.02893
\bibitem[Cristea et al.(2025)]{Cristea2025} Cristea, A.~A., Caiazzo, I., Cunningham, T., et al.\ 2025, arXiv:2507.13850
\bibitem[Ferrario et al.(1997)]{Ferrario1997} Ferrario, L., Vennes, S., Wickramasinghe, D.~T., Bailey, J.~A., \& Christian, D.~J.\ 1997, \mnras, 292, 205
\bibitem[Ferrario et al.(2015)]{Ferrario2015} Ferrario, L., de Martino, D., \& G\"ansicke, B.~T.\ 2015, \ssr, 191, 111
\bibitem[Gaia Collaboration et al.(2016)]{Gaia2016} Gaia Collaboration, Prusti, T., de Bruijne, J.~H.~J., et al.\ 2016, \aap, 595, A1
\bibitem[Gaia Collaboration et al.(2026)]{Gaia2026} Gaia Collaboration, Brown, A.~G.~A., Vallenari, A., et al.\ 2026, arXiv:2612.06191
\bibitem[Gentile Fusillo et al.(2021)]{Gentile2021} Gentile Fusillo, N.~P., Tremblay, P.-E., Cukanovaite, E., et al.\ 2021, \mnras, 508, 3877
\bibitem[Hardy et al.(2023)]{Hardy2023} Hardy, F., Dufour, P., \& Jordan, S.\ 2023, \mnras, 520, 6111
\bibitem[Hermes et al.(2012)]{Hermes2012} Hermes, J.~J., Kilic, M., Brown, W.~R., et al.\ 2012, \apjl, 757, L21
\bibitem[Hermes et al.(2017)]{Hermes2017} Hermes, J.~J., G\"ansicke, B.~T., Kawaler, S.~D., et al.\ 2017, \apjs, 232, 23
\bibitem[Hernandez et al.(2024)]{Hernandez2024} Hernandez, M.~S., Schreiber, M.~R., Parsons, S.~G., et al.\ 2024, \mnras, 528, 1576
\bibitem[Higgins \& Bell(2023)]{Higgins2023} Higgins, M.~E., \& Bell, K.~J.\ 2023, \aj, 165, 141
\bibitem[Jewett et al.(2024)]{Jewett2024} Jewett, G., Kilic, M., Bergeron, P., et al.\ 2024, \apj, 974, 12
\bibitem[Jewett et al.(2026)]{Jewett2026} Jewett, G., Kilic, M., Bergeron, P., et al.\ 2026, arXiv:2611.08736
\bibitem[Kilic et al.(2021a)]{Kilic2021a} Kilic, M., Bergeron, P., Blouin, S., \& B\'edard, A.\ 2021a, \mnras, 503, 5397
\bibitem[Kilic et al.(2021b)]{Kilic2021b} Kilic, M., Kosakowski, A., Moss, A.~G., Bergeron, P., \& Conly, A.~A.\ 2021b, \apjl, 923, L6
\bibitem[Kilic et al.(2023)]{Kilic2023} Kilic, M., Moss, A.~G., Kosakowski, A., et al.\ 2023, \mnras, 518, 2341
\bibitem[McMahon et al.(2013)]{McMahon2013} McMahon, R.~G., Banerji, M., Gonzalez, E., et al.\ 2013, Msngr, 154, 35
\bibitem[Oliveira da Rosa et al.(2024)]{OliveiraDaRosa2024} Oliveira da Rosa, G., Kepler, S.~O., C\'orsico, A.~H., et al.\ 2024, \apj, 974, 314
\bibitem[Pshirkov et al.(2020)]{Pshirkov2020} Pshirkov, M.~S., Dodin, A.~V., Belinski, A.~A., et al.\ 2020, \mnras, 499, L21
\bibitem[Reding et al.(2020)]{Reding2020} Reding, J.~S., Hermes, J.~J., Vanderbosch, Z., et al.\ 2020, \apj, 894, 19
\bibitem[Ricker et al.(2015)]{Ricker2015} Ricker, G.~R., Winn, J.~N., Vanderspek, R., et al.\ 2015, JATIS, 1, 014003
\bibitem[Schwab(2021)]{Schwab2021} Schwab, J.\ 2021, \apj, 906, 53
\bibitem[Shingles et al.(2021)]{Shingles2021} Shingles, L., Smith, K.~W., Young, D.~R., et al.\ 2021, TNSAN, 7, 1
\bibitem[Smith et al.(2020)]{Smith2020} Smith, K.~W., Smartt, S.~J., Young, D.~R., et al.\ 2020, \pasp, 132, 085002
\bibitem[Strohmayer(2005)]{Strohmayer2005} Strohmayer, T.~E.\ 2005, \apj, 627, 920
\bibitem[Tonry et al.(2018)]{Tonry2018} Tonry, J.~L., Denneau, L., Heinze, A.~N., et al.\ 2018, \pasp, 130, 064505
\bibitem[Tremblay et al.(2015)]{Tremblay2015} Tremblay, P.-E., Gianninas, A., Kilic, M., et al.\ 2015, \apj, 809, 148
\bibitem[Vincent et al.(2024)]{Vincent2024} Vincent, O., Barstow, M.~A., Jordan, S., et al.\ 2024, \aap, 682, A5
\bibitem[Williams et al.(2025)]{Williams2025} Williams, K.~A., Martinez, Z., \& Ornelas, M.\ 2025, \apj, 994, 12
\bibitem[Zechmeister \& K\"urster(2009)]{Zechmeister2009} Zechmeister, M., \& K\"urster, M.\ 2009, \aap, 496, 577

\end{thebibliography}

\end{document}